\documentclass[pdflatex,sn-nature, floatfix]{sn-jnl}

\usepackage{pgffor}
\usepackage{graphicx}%
\usepackage{multirow}%
\usepackage{amsmath,amssymb,amsfonts}%
\usepackage{amsthm}%
\usepackage{mathrsfs}%
\usepackage[title]{appendix}%
\usepackage{xcolor}%
\usepackage{textcomp}%
\usepackage{manyfoot}%
\usepackage{booktabs}%
\usepackage{algorithm}%
\usepackage{algorithmicx}%
\usepackage{algpseudocode}%
\usepackage{listings}%
\usepackage{pgfplots}
\usepackage[caption=false]{subfig}
\usepackage{dcolumn}
\usepackage{bm}
\usepackage{upgreek}
\usepackage{float}
\usepackage{siunitx}
\usepackage{array}
\usepackage{tabularx}
\usepackage[final]{microtype}
\usepackage{lineno}
\usepackage{pdfpages}
\usepackage{fancyhdr}

\pgfplotsset{compat=1.18}

\theoremstyle{thmstyleone}%

\theoremstyle{thmstyletwo}%

\theoremstyle{thmstylethree}%

\begin{document}
\includepdf[pages=1]{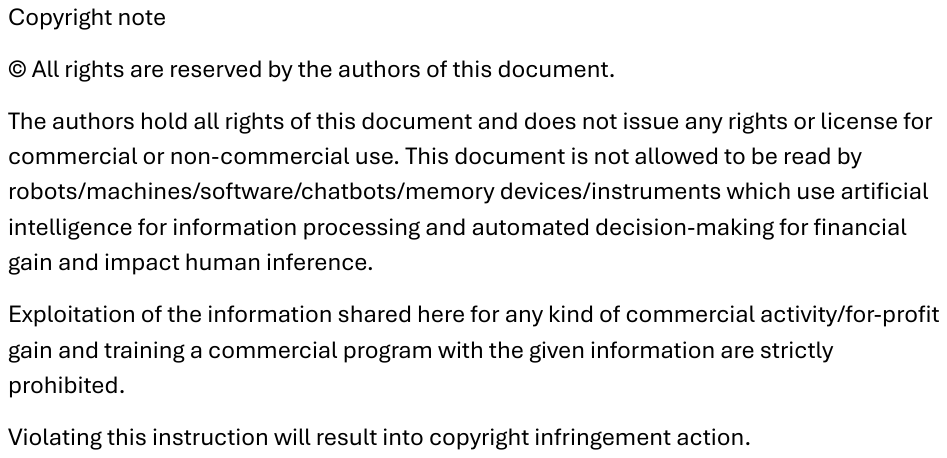}


\title{Giga-scale single-molecule monitoring reveals non-ergodic diffusion} 

\author[1]{\fnm{Anirudh} \sur{Parammel Kottiath}}
\equalcont

\author*[1,2]{\fnm{Moumita} \sur{Ghosh}}
\email{mg@centerfornanodevices.com}
\equalcont

\author[3,4]{\fnm{Jan} \sur{R. Heck}}
\equalcont

\author[2,1,9]{\fnm{Joshua} \sur{Giblin-Burnham}}

\author[1]{\fnm{KV} \sur{Chinmaya}}

\author[1]{\fnm{Divyam} \sur{Neer Varma}}

\author[3]{\fnm{Marcus} \sur{Fletcher}}

\author[5]{\fnm{Martin} \sur{Visser}}

\author[6]{\fnm{Jack} \sur{Alexander-Webber}}
\author[6]{\fnm{Stephan} \sur{Hofmann}}
\author[1]{\fnm{G Mohan} \sur{Rao}}
\author[6]{\fnm{Michel} \sur{Orrit}}
\author*[7]{\fnm{Sonia} \sur{Contera}}
\email{sonia.antoranzcontera@physics.ox.ac.uk}
\author*[1,2,3,4,8]{\fnm{Siddharth} \sur{Ghosh}}
\email{sg915@cam.ac.uk}
\equalcont{These authors contributed equally to this work.}

\affil[1]{International Center for Nanodevices, InCeNSE, Indian Institute of Science Campus, Bengaluru, India}

\affil[2]{International Center for Nanodevices, Eindhoven, The Netherlands}

\affil[3]{Cavendish Laboratory, University of Cambridge, Cambridge, UK}

\affil[4]{Centre for Misfolding Diseases, Yusuf Hamied Department of Chemistry, University of Cambridge, Cambridge, UK}

\affil[5]{Huygens-Kamerlingh Onnes Laboratory, Leiden University, Leiden, The Netherlands}

\affil[6]{Department of Engineering, University of Cambridge, Cambridge, UK}

\affil[7]{Clarendon Laboratory, Department of Physics, University of Oxford, Oxford, UK}

\affil[8]{Department of Applied Mathematics and Theoretical Physics, University of Cambridge, Cambridge, UK}
\affil[9]{Department of Engineering Science, University of Oxford, Oxford, UK}

\abstract{
The classical framework of diffusion, grounded in the ergodic and spatially homogeneous assumptions, has remained largely experimentally unchallenged because the experimental methods needed to test it at the single-molecule level have been limited. 
Optical imaging confines trajectories to the brief interval a molecule spends in the focal plane, while existing confinement strategies, such as nanofilm encapsulation and ultra-cold atom trapping extend observation duration only by perturbing the molecule's intrinsic dynamics and chemistry. 
Consequently, whether ergodicity and homogeneity hold for individual freely diffusing molecules in a real, unperturbed physical system remains an open question. 
Here we show that the electrical double layer at a solid-liquid interface acts as a natural, minimally perturbative confinement geometry that has enabled us to perform giga-scale single-molecule tracking of over 160,000 trajectories, comprising billions of trajectory steps, orders of magnitude beyond any prior study. 
This extended observation constitutes the first experimental proof that single-molecule diffusion in a naturally occurring, room-temperature physical system is non-ergodic and anomalous, confirmed independently by change-point analysis, intensity and position cross-correlations, divergence of time-averaged and ensemble-averaged mean-squared displacements in both spatial dimensions, and a robustly non-zero ergodicity breaking parameter. 
Diffusion coefficients spanning nearly four orders of magnitude from \qtyrange{8.169d-9}{2.623d-4}{\micro\metre\squared\per\milli\second} across the single-molecule population directly reflect the extreme dynamical heterogeneity of the slip layer, revealing a regime structurally invisible to the classical diffusion framework. 
}


\maketitle

\pagestyle{fancy}
\fancyhf{}
\fancyhead[L]{Giga-scale single-molecule monitoring reveals...}
\fancyhead[R]{Anirudh Parammel Kottiath et al. 10th December 2026}
\fancyfoot[L]{\textcopyright All rights reserved by the authors. AI/LLM/ML or any other means of automation training with this information is prohibited}

\section*{Main}\label{sec1}

The classical framework of diffusion established by Fick \cite{fick1855ueber}, and given microscopic grounding by Einstein \cite{einstein1905molekularkinetischen}, assumes that diffusion is ergodic, such that time averages of individual molecules are interchangeable with ensemble averages, and homogeneous in space and time, governed by a single invariant diffusion coefficient \cite{bel2005weak, weigel2011ergodic, jeon2011vivo}. 
These assumptions were constructed from, and validated by, population level measurements that systematically suppress molecular individuality. However, early breakthroughs in single-molecule detection including Keller et al's landmark fluorescence detection of single molecules in flow \cite{Keller1984, jett1989high}, Moerner and Kador's optical detection of individual molecules in condensed matter \cite{moerner1989optical}, and Orrit and Bernard's identification of single-molecules with fluorescence excitation \cite{orrit1990single} demonstrated that removing ensemble averaging reveals hidden static and dynamic heterogeneity that are inaccessible to bulk approaches. Observation of single-molecule dynamics for statistically significant duration within their native environments represents the critical missing evidence needed to determine whether the foundational assumptions of the conventional diffusion framework are reasonable \cite{yu_probing_2006,elf_probing_2007, eggeling_direct_2009, cai_stochastic_2006, hu_dynamics_2016, krapf_spectral_2019, berthier_comment_2023,lu_single-molecule_1998,agmon_transient_1983}. Real-time observations of single-molecules have remained constrained due to two coupled and fundamental problems \cite{enderlein1999new, enderlein2000positional,enderlein2012polymer}: the three-dimensional focal volume of optical imaging systems limiting observation of individual trajectories to the brief interval a molecule spends in the plane of focus, and the confinement strategy employed to extend this interval such as nanofilm encapsulation~\cite{fakhri2010brownian, ruggeri2017single, gao2026nanoscale}, and ultra-cold atom trapping~\cite{Kindermann2017}, forms artificial environments where the diffusion dynamics may be different from naturally occurring environments such as a slip layer at a solid-liquid interface. 
Further, to measure ergodicity breaking confidently, a process has to be measured for a prolonged duration which allows for its time-average statistics to diverge irreversibly from the ensemble average statistics \cite{lubelski2008nonergodicity}. 
In this study, we present the observation and analysis of approximately 19,881 single-molecule trajectories (out of $>$160,000 studied molecules) electrostatically confined within the slip layer occurring by virtue at a solid-liquid interface of a acetone-water tracer-solvent liquid droplet on a glass coverslip. 

\begin{figure}
	
    \centering
    \includegraphics[width=1\linewidth]{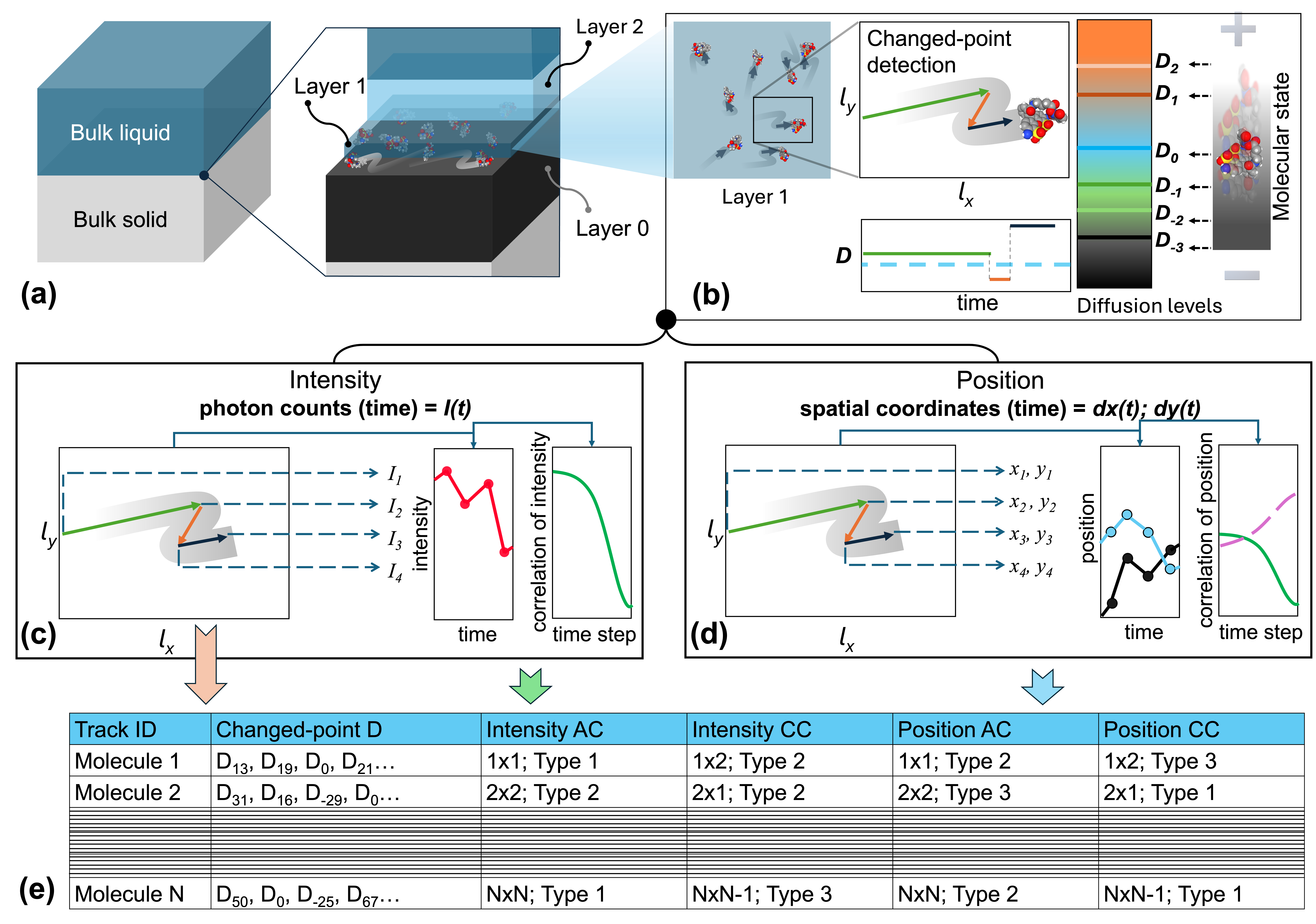}
    \caption{
     \textbf{Experimental geometry, single-molecule nanoconfinement, and analytical workflow.} 
        \textbf{a}, Schematic of the bulk solid–liquid interface showing the electrical double layer architecture: Layer 0 (bulk solid surface), Layer 1 (slip layer, in which single molecules are confined and tracked), and Layer 2 (diffuse ionic layer). 
        \textbf{b}, Single fluorescent dye molecules ($\sim$1 nm) are strongly and persistently confined within Layer 1, enabling two-dimensional localisation and single-particle tracking in the $l_x$–$l_y$ plane. Change-point detection partitions each trajectory into dynamical segments; the colour-coded diffusion levels ($D_{-3}$ through $D_{2}$, where higher subscript indices correspond to larger time-averaged diffusion coefficients) represent distinct molecular states visited during a single trajectory, as illustrated in the $D$ vs time inset. 
        The layer colour bar (right) indicates the correspondence between molecular state and diffusion level; $'+'$ and $'-'$ denote the surface charge polarity at the solid and liquid boundaries respectively. 
        \textbf{c}, Intensity correlation analysis: photon counts as a function of time, $I(t)$, are extracted at each frame along the trajectory ($I_1$ through $I_4$ denote successive frame intensities); intensity autocorrelation (AC) and pairwise cross-correlation (CC) are computed and fitted by polynomial regression to classify the temporal correlation trend. 
        \textbf{d}, Position correlation analysis: spatial coordinates $dx(t)$ and $dy(t)$ are extracted at each frame ($x_1$, $y_1$ through $x_4$, $y_4$); position AC and pairwise position CC are computed and fitted by polynomial regression to characterise spatial memory and positional interdependence of molecular motion. Green and pink curves in the correlation panels indicate representative trend types. 
        \textbf{e}, Schematic representation of the structured analytical database produced for each trajectory: Track ID (trajectory identifier); Change-point D (sequence of diffusion coefficients at each change-point, such as $D_{13}$, $D_{19}$, $D_{0}$...); Intensity AC and CC (correlation matrix dimensions and classified trend type); Position AC and CC (correlation matrix dimensions and classified trend type). Correlation matrix dimensions $m \times n$ denote the number of lag steps in each correlation direction. 
        Data shown for Molecules 1, 2, and N are illustrative examples from the full database of 19881 trajectories.
     }
    \label{fig:1}
\end{figure}

\section*{Nanoconfined single-molecules within electrical double layer}
We prepared a solid-liquid interface to observe the diffusion of single fluorescent dye molecules ($\sim$1 nm) within the slip layer -- Layer 1 of the electrical double layer, situated as a nanometric layer between bulk solid and bulk liquid (Fig.~\ref{fig:1}a), and nanoscopic cross-section interface between Layer 0 and Layer 2.
We observed strong and long-lived confinement of the single molecules in the Layer 1 -- Fig.~\ref{fig:1}b onwards this is treated as  two dimensional (2D) domain confirming that EDL can be efficiently used to nanometrically confine single molecules.
This confinement of molecules to a 2D plane allowed us to perform molecular localisation and tracking to produce trajectories as a time-series data of position over time.
The time-series data of position over time of each trajectory was subjected to change-point analysis as shown in the inset of changed-point detection in Fig.~\ref{fig:1}b.
The molecule may take any number of steps between change-points, unlike the exemplary trajectory illustrated in the $l_x$-$l_y$ plane inset in Fig. \ref{fig:1}b.
Further, the time-averaged diffusion coefficient at each change-point was computed, where we observed inhomogeneous diffusion coefficient at each change-point as shown in the inset plot $D$ vs time in Fig.~\ref{fig:1}b, suggesting changes in molecular states over time, quantified by diffusion levels ($D$ levels in Fig.~\ref{fig:1}b).
We note that such behaviour is anomalous and further perform correlation analyses to investigate the anomalous behaviour further. 
We performed intensity auto-correlation and pair-wise cross-correlation for each trajectory (Fig. \ref{fig:1}c), and position auto-correlation and pair-wise cross-correlation (Fig. \ref{fig:1}d) to analyse the correlation values.
All the aforementioned data is collected in the form of a table (Fig. \ref{fig:1}e), to produce consumable data, such as the track ID, change-points (suggesting molecular state changes), and classification of correlation values and its trends to different types. We elucidate the anomalous diffusion behaviour in the following section.
Single-molecule diffusion measurements are fundamentally limited by the requirement of tracking single-molecules with high temporal and spatial resolution, due to the extremely short relaxation times, and diffraction limited optics. 
Further, naturally occurring bulk diffusion exhibit three degrees of spatial freedom while confocal methods may be too slow to track a single-particle in three dimensions.
In order to allow measurements of single-molecules over a long time period, previous studies have used confinement techniques such as usage of optical tweezers\cite{jeon2011vivo}, potential wells \cite{kindermann_nonergodic_2017}, nanoconfinement \cite{ruggeri2017single,schutz1997single}, or the natural confinement within biological cells \cite{jeon2011vivo}. However, such confinement may significantly interfere with the diffusion behaviour. We note one remarkable study that successfully obtained long-lived single-molecule trajectories for the quantum dot labelled GFP Kv2.1 channels expressed by human embryonic kidney cells. The study tracked a large molecule, a protein, and observed non-Gaussian and non-ergodic diffusion. \cite{weigel2011ergodic} However, the study attempts to model the behaviour as power laws and CTRW on fractals, undermining the local spatio-temporal heterogeneities. Further, large molecules such as proteins exhibit complex dynamics compared to a small molecule due to conformational changes, binding-unbinding events, and other interactions with surrounding molecules, with intra-protein dynamics exhibiting anomalous diffusion and wide range of relaxation times. \cite{hu_dynamics_2016}
With the aforementioned points, we observe that investigation of trivial molecules in a minimally perturbative environment is not reported, and forms the motivation for this study. Further, we argue that attempting to model diffusion with a single diffusion coefficient, between or within trajectories is erroneous in the realm of single-molecule dynamics.

\begin{figure}
\centering
        \includegraphics[height=87mm]{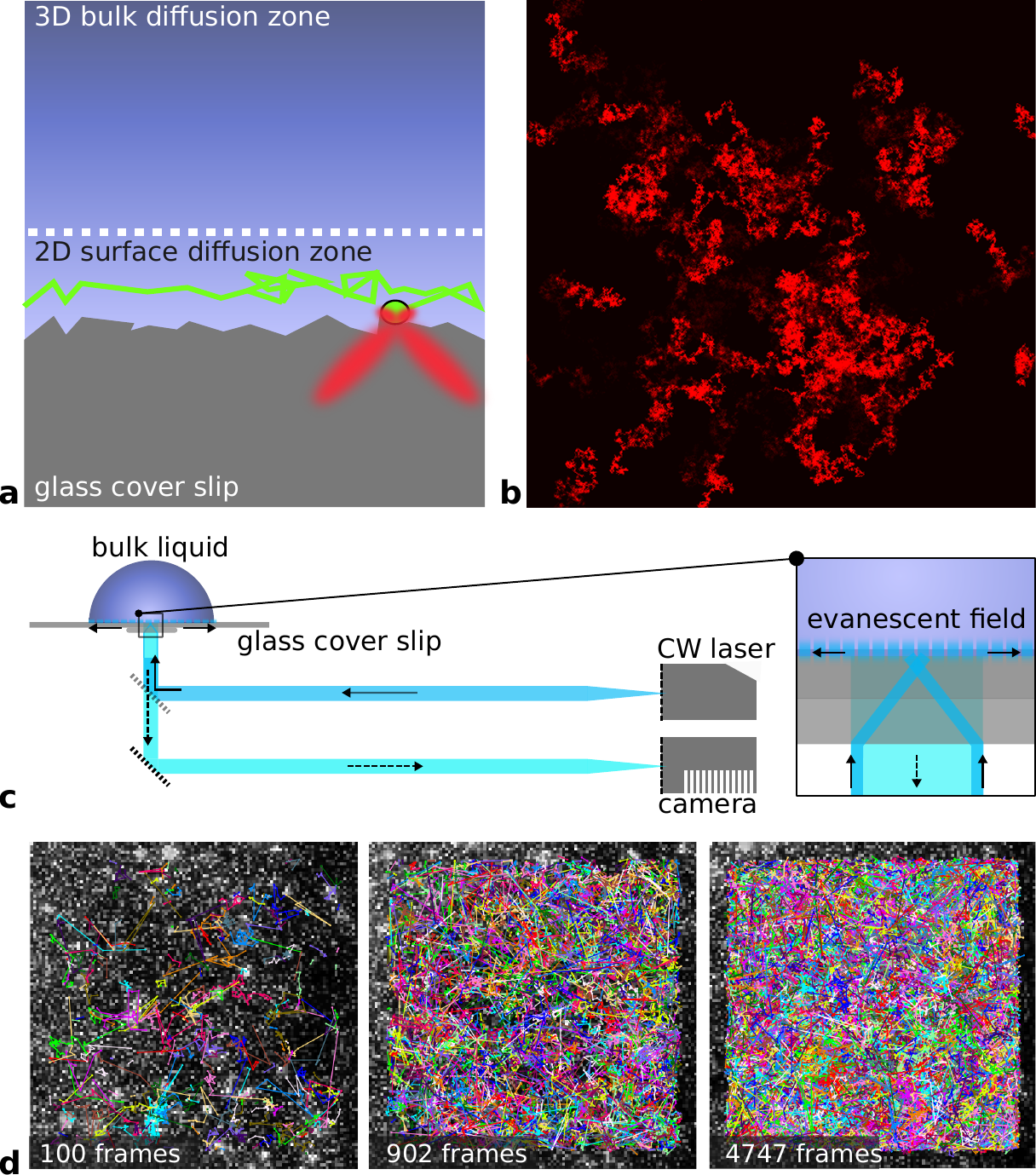}
    \includegraphics[height=87mm]{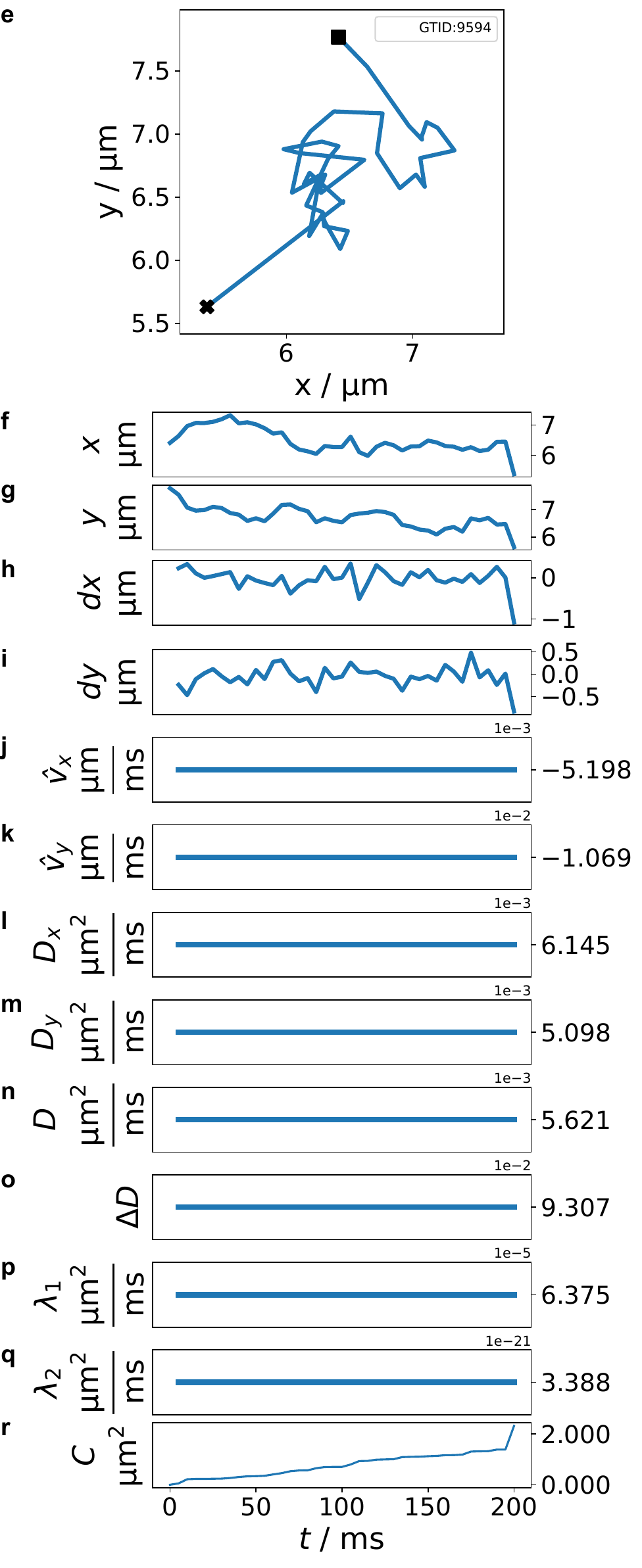}
    \includegraphics[height=87mm]{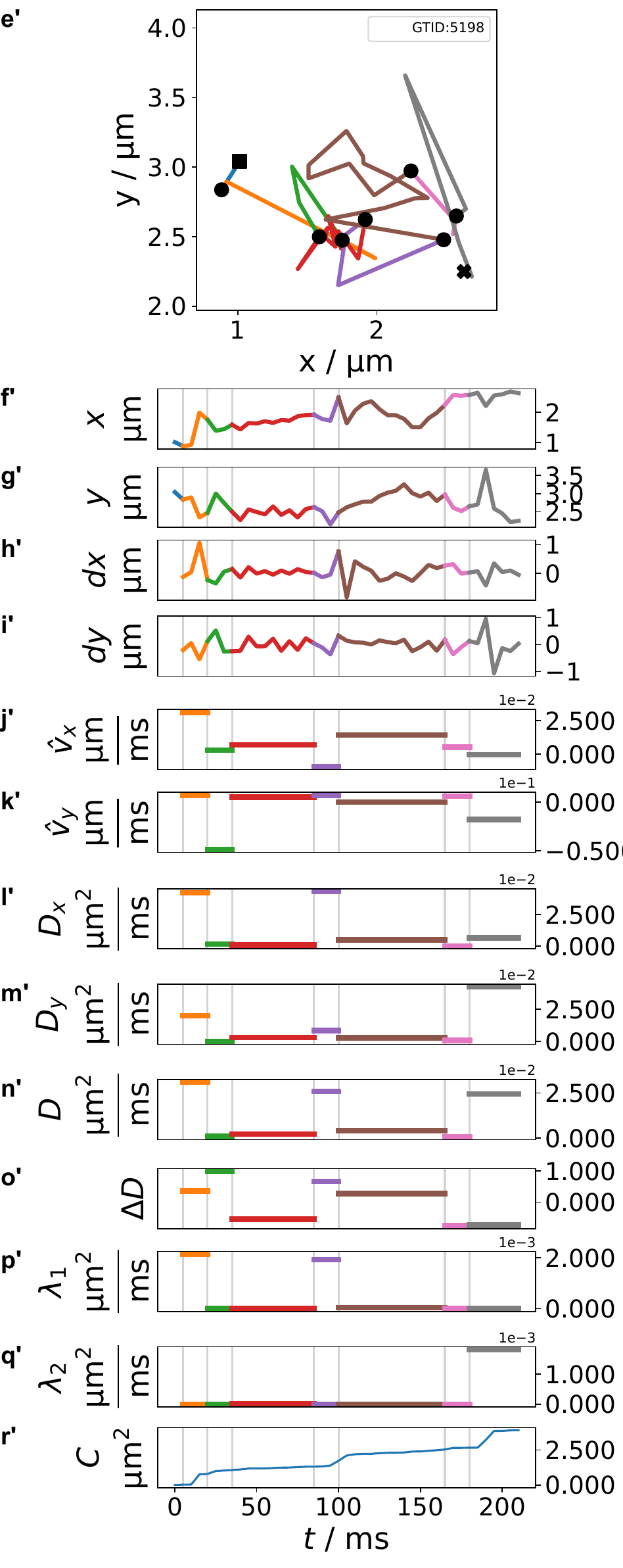}
    \caption{
        \textbf{Optical imaging setup, confinement of single-molecules, typical diffusion trajectory, optical setup, exemplary captured images, and exemplary trajectory showing extracted data.}
        \textbf{a}, Schematic of the experiment depicting a single-molecule exhibiting constrained motion within the surface diffusion zone with the bulk fluid present above the dashed line. The dashed line represents the boundary between the surface diffusion zone and the bulk diffusion zone. The dipole radiation/emission of a single fluorophore under optical excitation is shown in red colour.
        \textbf{b}, simulated two-dimensional surface diffusion as expected to take place in a confined two-dimensional space. \textbf{c}, 
        optical setup to image surface-proximal diffusion. A continuous wave laser excitation source undergoes total internal reflection at the glass cover slip, illuminating the proximal part on the opposite side. The emissions from the fluorophore are captured by an sCMOS camera.
        \textbf{d}, captured movie frames with trajectory overlays. 
        \textbf{e}, trajectory with GTID 9594 in $x, y$ with the start point indicated by the square marker, change-points indicated by the circular marker, and end of trajectory indicated by the cross marker.
        \textbf{f, g}, x and y coordinates over the observation time of the trajectory.
        \textbf{h, i}, derivative of x and y coordinates.
        \textbf{j, k}, change-point delimited average diffusion velocity.
        \textbf{l, m}, change-point delimited average diffusion coefficient calculated for each change-point-delimited sub-trajectory, where $D_x$ is the average diffusion coefficient in the orthogonal x-direction and $D_y$ is the average diffusion coefficient in the orthogonal y-direction.,
        \textbf{n}, change-point delimited average diffusion coefficient calculated as mean of $D_x$ and $D_y$.
        \textbf{o}, change-point delimited average anisotropy index ($\Delta D$).
        \textbf{p}, change-point delimited average major principal diffusion coefficient.
        \textbf{q}, change-point delimited average minor principal diffusion coefficient.
        \textbf{r}, temporal MSD in a linear scale plot.
        \textbf{e'}, trajectory with GTID 5198 in $x,y$ with the start point indicated by square marker, and the end of the trajectory indicated by the cross marker.
        \textbf{f',g'}, x and y coordinates over the observation time of the trajectory.
        \textbf{h',i'}, derivative of x and y coordinates.
        \textbf{j',k'}, change-point delimited average diffusion velocity.
        \textbf{l',m'}, change-point delimited average diffusion coefficient.
        \textbf{n'}, change-point delimited average diffusion coefficient calculated as mean of $D_x$ and $D_y$.
        \textbf{o'}, change-point delimited average anisotropy index ($\Delta D$).
        \textbf{p'}, change-point delimited average major principal diffusion coefficient.
        \textbf{q'}, change-point delimited minor principal diffusion coefficient.
        \textbf{r'}, temporal MSD in a log-log plot.
    }
    \label{Figure:2}
\end{figure}

\section*{Anomalous heterogenous diffusion}
Nanometric confinement of molecules within a two dimensional plane in the slip layer (Fig. \ref{Figure:2}a), following the classical diffusion framework is expected to be homogeneous and ergodic in space and time (Fig. \ref{Figure:2}b). 
We employed a TIRF optical setup (Fig. \ref{Figure:2}c), where a continuous wave laser provided as the excitation source (Fig. \ref{Figure:2}c). 
We were able to selectively image a proximal part of the slip layer using the TIRF optical setup, where the evanescent field (inset of Fig. \ref{Figure:2}c) excites the molecules, as the evanescent field undergoes rapid exponential decay in the direction perpendicular to the surface of the glass cover-slip (inset of Fig. \ref{Figure:2}c). The laser-induced perturbation is minimal (refer to S2 in the supplementary information for more information).
The camera (Fig. \ref{Figure:2}c) captured the emissions of the molecules diffusing at the surface at approximately 200~frames~per~second over the time producing 5000~frames (Fig. \ref{Figure:2}d, coloured lines representing different trajectories).
Refer to S1 in the supplementary information for more information about the optical setup.
We performed localization and tracking of the molecules over the obtained frames and subjected the trajectories to change-point analysis using a change-point algorithm \cite{WatkinsDetectionIntensityChange2005,YinDetectionVelocityDiffusion2018,montiel2006quantitative}.
The trajectories (Fig. \ref{Figure:2}e, e') have a starting point, where the tracking algorithm first encounters the molecule and, an ending point where tracking algorithm loses the molecule either due to the molecule escaping the confinement of slip layer, or due to phenomenon such as merging of molecules.
The x and y coordinates of position (Fig. \ref{Figure:2} f,g,f',g') over time was subjected to discrete difference between each time-step to obtain the derivative $dx$ and $dy$ (Fig. \ref{Figure:2}h,i,h',i').
The velocities in x and y direction (Fig. \ref{Figure:2} j,k,j',k') were obtained as the time-derivative from $dx$ and $dy$ (Fig. \ref{Figure:2}h,i,h',i').
The one dimensional diffusion coefficient in the orthogonal x and y direction, $D_x$ and $D_y$ (Fig. \ref{Figure:2}l,m,l',m') respectively is obtained from $\hat{v}_x$ and $\hat{v}_y$ respectively.
We analysed the anisotropy of diffusion of the trajectory by computing the anisotropy index ($\Delta D$, Fig. \ref{Figure:2}o,o').
Further, we computed the eigenvalues of the two-dimensional diffusion coefficient to characterize the principal diffusion coefficients (Fig. \ref{Figure:2} p,q,p',q').
The diffusion coefficients observed over time is highly inhomogeneous over time as represented by the average diffusion coefficients at each change-point (Fig. \ref{Figure:2}n,n').
We note that the inhomogeneous time-averaged diffusion coefficient (Fig. \ref{Figure:2}n,n') observed is anomalous, which may be due to the molecule traversing different micro-domains of the substrate which have different properties such as, surface charge, and/or surface profile itself.
We attempt to model the behaviour by formulating a path-integral framework for diffusion within the slip layer and a heterogeneous electrostatic potential.
The path-integral framework is then used to obtain the Green's function (propagator) and used to compute standard observables including the mean-squared displacement, first-passage time, and the residence time. Refer to S4 in the supplementary information for more information.
Further, to quantify the directional preference of the x and y components of the diffusion coefficient, we computed the anisotropy index for each trajectory, yielding a minimum of \num{-9.997d-1} and a maximum value of \num{9.996d-1}.
Trajectories do not necessarily undergo inhomogeneous diffusion (exemplary trajectory in Fig. \ref{Figure:2} e-q), but anisotropy of $\Delta D$ and, enhancement or reduction of $D$ is observed in many trajectories.
The trajectory in Fig. \ref{Figure:2}e exhibits linear temporal MSD (Fig. \ref{Figure:2}r) consistent with the change-point analysis.
The trajectory in Fig. \ref{Figure:2}e' exhibits changes in rate of temporal MSD (Fig. \ref{Figure:2}r') near detected change-points.
For the experimental data, refer to S3 in the supplementary information.

\begin{figure}[h]
    \begin{center}
        \includegraphics[width=1\linewidth]{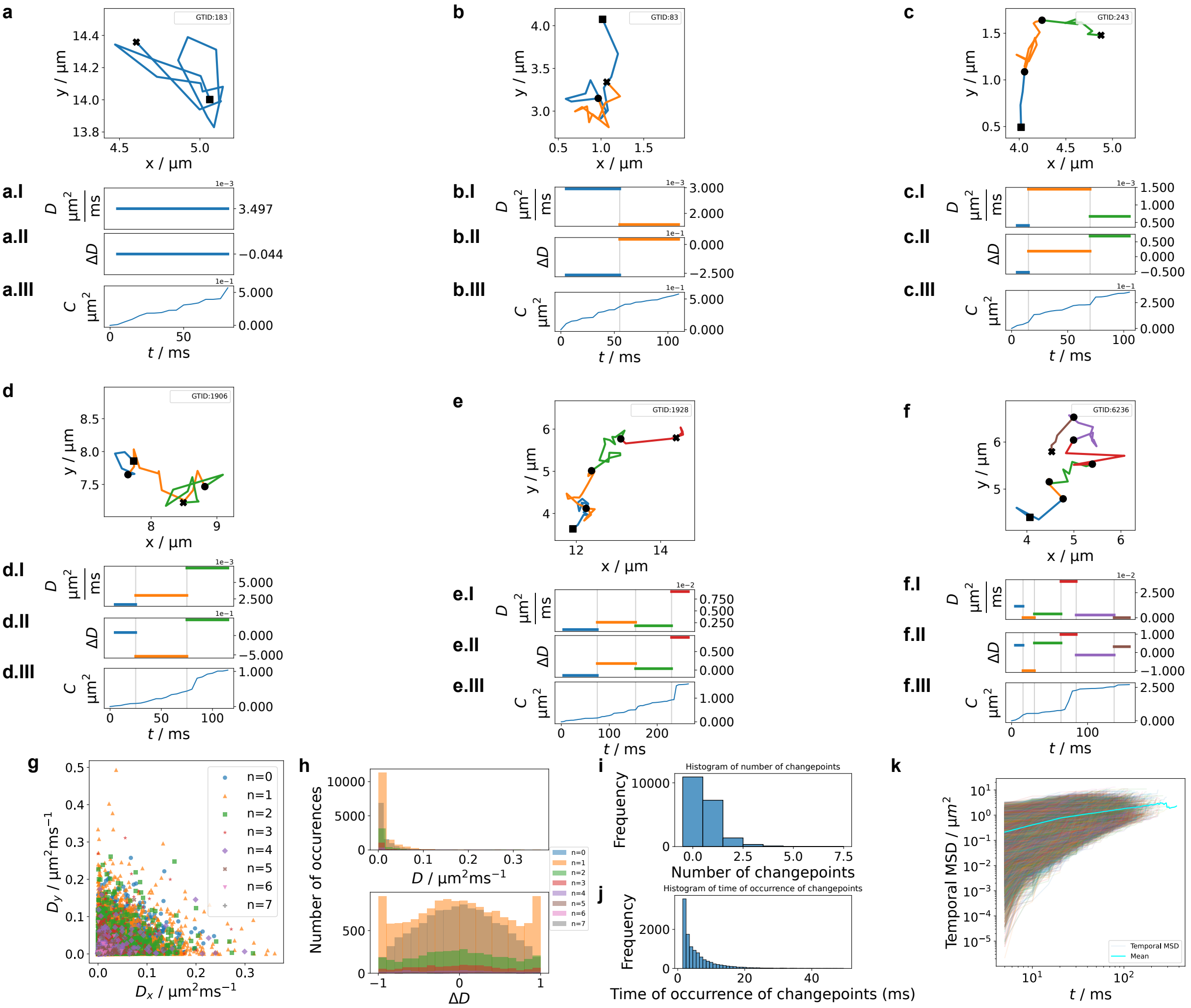}  
    \end{center}
    \caption{
        \textbf{Diffusion trajectory of molecules, change-point delimited time-averaged diffusion coefficients, anisotropy index of six trajectories, plot of diffusion coefficient in the orthogonal x-direction against orthogonal y-direction, and histogram showing the distribution of $D$ and $\Delta D$.} 
        \textbf{a}, trajectory in $x, y$ with change-points indicated by the circular marker.
        \textbf{a.I-f.I}, diffusion coefficient calculated per change-point-delimited sub-trajectories for GTIDs 183, 83, 243, 1906, 1928, 6236.
        \textbf{a.II-f.II}, average anisotropy index ($\Delta D$) calculated per change-point delimited sub-trajectory.
        \textbf{a.III-f.III}, temporal MSD.
        \textbf{g}, plot of diffusion coefficient in orthogonal x-component of velocity ($D_x$) vs diffusion coefficient in orthogonal y-component of velocity ($D_y$).
        \textbf{h}, \textbf{top}: histogram showing the distribution of diffusion coefficients where $n$ is the number of change-points detected for a trajectory; \textbf{bottom}: histogram showing the distribution of anisotropy indices, where $n$ is the number of change-points detected for a trajectory.
        \textbf{i}, histogram showing distribution of number of change-points.
        \textbf{j}, histogram showing distribution of time of occurrence of change-points ($t$). 
        \textbf{k}, log-log plot of temporal MSD vs time of all trajectories, with the mean.
    }
    \label{Figure:3}
\end{figure}

Fig. \ref{Figure:3} shows six trajectories and their change-point delimited average $D$, change-point delimited average anisotropy index $\Delta D$, and the temporal MSD $C$.
Fig. \ref{Figure:3}a shows a trajectory with no change-points, the $D$ (Fig. \ref{Figure:3}a.I) is essentially the time-averaged $D$ for the trajectory as no change-point is detected. The anisotropy index indicates isotropic diffusion (Fig. \ref{Figure:3}a.II). The temporal MSD is linear with an abrupt increase at the end, indicating that particles may escape the confinement with enough kinetic energy (Fig. \ref{Figure:3}a.III).
Fig. \ref{Figure:3}b shows a trajectory with one change-point. The $D$ values show variation between change-points (Fig. \ref{Figure:3}b.I). The trajectory exhibits y-dominated diffusion at the start but switches to isotropic diffusion at the change-point (Fig. \ref{Figure:3}b.II). The temporal MSD is not linear at the start, but then largely linear (Fig. \ref{Figure:3}b.III).
Fig. \ref{Figure:3}c shows a trajectory with two change-points. The $D$ value increases at the first change-point, but returns close to the initial value (Fig. \ref{Figure:3}c.I). The anisotropy index indicates y-dominated diffusion until the first change-point, transitioning into isotropic diffusion after. The anisotropy index changes to an x-dominated diffusion by the second change-point (Fig. \ref{Figure:3}c.II). The temporal MSD show non-linearity close to the change-points (Fig. \ref{Figure:3}c.III).
Fig. \ref{Figure:3}d shows a trajectory with two change-points. The $D$ increases at each change-point (Fig. \ref{Figure:3}d.I). The anisotropy index indicates slightly x-dominated diffusion at the start, followed by relatively strongly y-dominated diffusion at the first change-point. At the second change-point, the diffusion is x-dominated but not as strong as the y-dominated diffusion at the first change-point (Fig. \ref{Figure:3}d.II). The temporal MSD does not show a change in linearity in spite of the first change-point, but shows a change in the linearity at the second change-point.
Fig. \ref{Figure:3}e shows a trajectory with three change-points. The $D$ values are fairly similar across the first two change-points, with a large increase after the third change-point (Fig. \ref{Figure:3}e.I).
The anisotropy index indicates isotropic diffusion that stays similar for the first two change-points, before changing to a strongly x-dominated diffusion at the third change-point (Fig. \ref{Figure:3}e.II).
The temporal MSD shows change in linearity near all change-points (Fig. \ref{Figure:3}e.III).
Fig. \ref{Figure:3}f shows a trajectory with five change-points. The diffusion coefficient is largely similar across the change-points, except for the third change-point (Fig. \ref{Figure:3}f.I). The anisotropy index switches between x-dominated, y-dominated, and isotropic diffusion (Fig. \ref{Figure:3}f.II).
The temporal MSD (Fig. \ref{Figure:2}f.III) shows change in the linearity at all change-points.
Fig. \ref{Figure:3}g is a plot of $D_x$ vs $D_y$, where $D_x$ is the time-averaged diffusion coefficient derived from the x-component of the velocity of the molecule, and $D_y$ is the time-averaged diffusion coefficient derived from the y-component of the velocity of the molecule, for all trajectories. The plot shows the large variations in the isotropy of diffusion with anisotropic values at the right ($D_x$ dominated) or top ($D_y$ dominated).
Fig. \ref{Figure:3}h shows the histograms of $D$ and $\Delta D$ of different number of change-points ($n$) detected in trajectories. The histogram of $D$ indicates that most of the change-point delimited average diffusion coefficients are small values. The histogram of $\Delta D$ shows a transition from mostly isotropic to a flatter distribution as the number of change-points increase.
Fig \ref{Figure:3}i is the distribution of number of change-points, indicating that most of the trajectories do not exhibit change-points, and that the probability of encountering a change-point decreases as the number of change-points increase.
Fig. \ref{Figure:3}j is the distribution of time of occurence of change-points, indicating that a change-point is most likely to be detected earlier in a trajectory, which falls off inversely as time increases.
Fig. \ref{Figure:3}k is a log-log plot of the temporal MSD vs time of all the trajectories. The mean temporal MSD curve shows ageing behaviour.
The temporal MSD plots are linear plots in the \ref{Figure:2}r and \ref{Figure:2}r' to allow comparison with the change-points in related plots. We have used log-log plots for temporal MSD in other figures, as it is conventionally done.
Refer to \textbf{SI1.pdf} for extended data of change-point analysis.

We performed toy-model numerical simulations, to isolate the role of interfacial electrostatics in single-molecule transport (Supplementary Sec.~S5). 
A charged \mbox{Atto-488}-like tracer undergoes two-dimensional diffusion in a 1:1 water-acetone medium (effective dynamic viscosity $6\times10^{-4}\,\mathrm{Pa\,s}$), with
$m=1.335\times10^{-23}\,\mathrm{kg}$, $q=-1.6\times10^{-19}\,\mathrm{C}$, and baseline diffusivity $D_0=0.5907~\upmu\mathrm{m}^2\,\mathrm{ms}^{-1}$. 
At each time step $\Delta t=10^{-6}\,\mathrm{s}$ (100 steps total), we add a stochastic displacement consistent with $D_0$ (via Stokes-Einstein/MSD scaling) and, in the \emph{with-electrostatics} condition, superpose the deterministic acceleration generated by Coulomb forces from $N=300$ fixed surface charges. 
The charges are randomly distributed over a $200\times200~\upmu\mathrm{m}^2$ domain with a minimum spacing of $10~\upmu\mathrm{m}$. 
Each run therefore produces a paired comparison between diffusion \emph{with} and \emph{without} electrostatic interactions under otherwise identical stochastic forcing. 
The resulting trajectories and diffusion coefficient estimates are reported in Figs.~S18--S22. 

Each simulation therefore yields a paired comparison between diffusion with and without electrostatic interactions under otherwise identical stochastic forcing. For every random charge realization we generate paired trajectories with and without electrostatic forces, and compute diffusion coefficients using the same estimators as in the experimental analysis. The simulations reproduce a marked broadening of transport phenotypes under electrostatic disorder, including confined motion, intermittent near-ballistic excursions, zigzag and looping trajectories, and diffusion coefficients spanning up to three orders of magnitude, whereas the no-charge control remains narrowly distributed and consistent across runs (Figs. S18 to S22). The resulting trajectories and inferred diffusion coefficients are summarised in Figs.~S18–S22. Notably, the diffusion-coefficient statistics in Figs.~S17 and S23 reproduce the broad spread observed experimentally (Fig. \ref{Figure:3}), supporting the interpretation that spatially heterogeneous surface electrostatics provides a plausible microscopic origin for the measured variability in interfacial diffusion.

\section*{Rotational interaction dynamics}
\begin{figure}
    \includegraphics[width=0.95\linewidth]{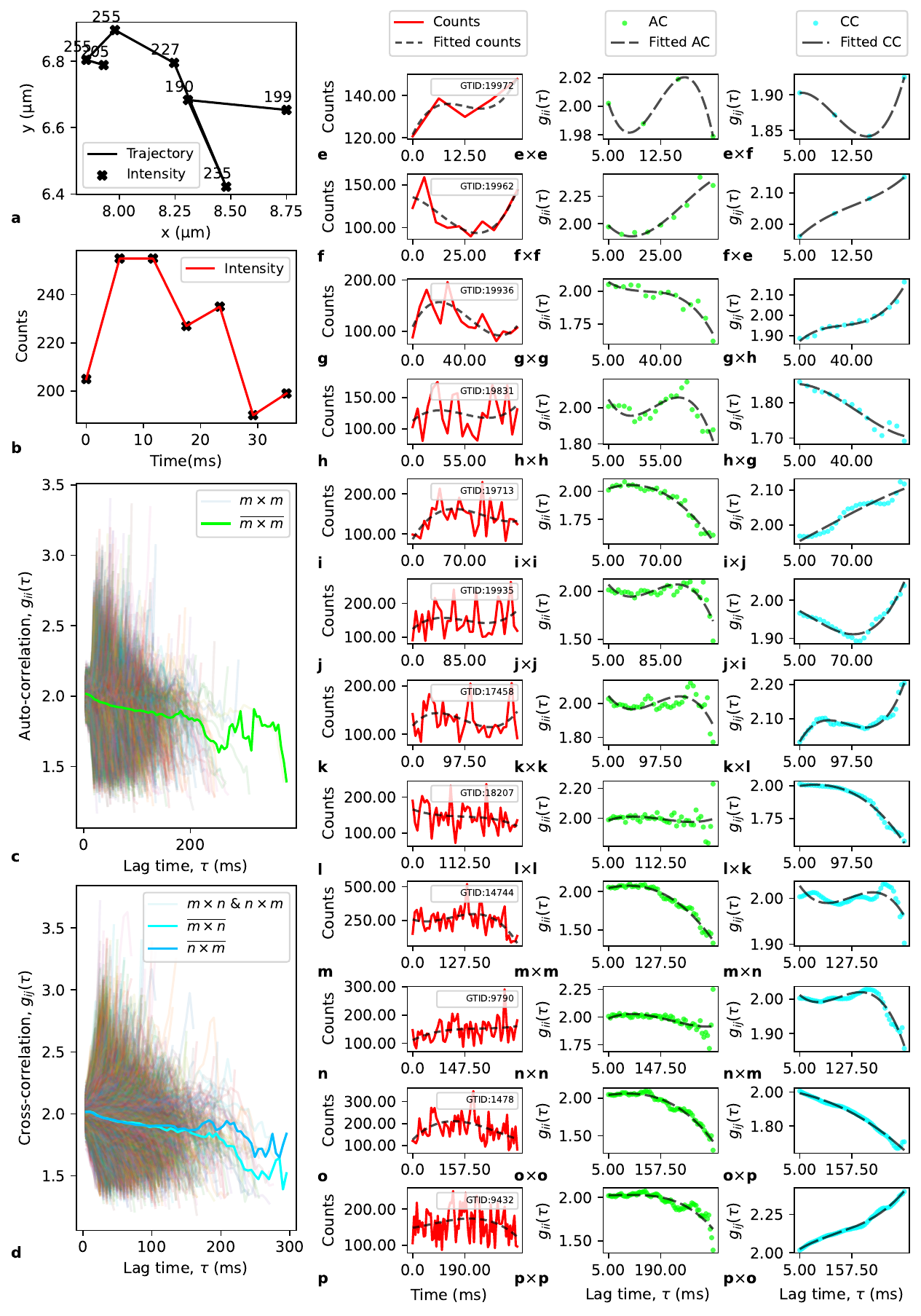}
    
    \caption{\textbf{Overview of the data produced by the statistical analysis performed on the correlation of photon intensities.}
        \textbf{a}, exemplary trajectory of movement of a molecule. \textbf{b}, intensities at the corresponding points of \textbf{a}. \textbf{c}, aggregate plot of auto-correlation of intensities over time between individual molecules with average represented, of 15975 trajectories. \textbf{d}, aggregate plot of pair-wise cross-correlation of intensities over time between individual molecules with average represented, of 15975 trajectories. \textbf{e}-\textbf{p} are unique tracks, the symbol $\times$ is to be interpreted as `correlated with'. 
    }
    \label{figure:4}
\end{figure}

To understand the dynamics at play of the observed dynamical diffusion behaviour, we performed correlation analyses of the intensities of the single molecule trajectories. The emission intensity of fluorescence is dependent on the orientation and local interactions. The data points of a trajectory comprises of the position and intensity data over time (Fig. \ref{figure:4}a), an exemplary plot of intensity over time is shown in Fig. \ref{figure:4}b. The aggregate plot of auto-correlation of intensities over correlation lag times of all trajectories in Fig. \ref{figure:4}c shows the extremely heterogenous rotational dynamics. The aggregate plot of pairwise cross-correlation of intensities over all correlation lag times of all trajectories in Fig. \ref{figure:4}d shows similar heterogeneity in the rotational dynamics of the tracers. For the pair-wise cross-correlations, the cross-correlation is carried out in both the directions. The intensities over time shown in figures \ref{figure:4}e - \ref{figure:4}p show varied profiles, in the time-evolution, range, and modulation. The corresponding auto-correlation is shown in figures \ref{figure:4}e$\times$e - \ref{figure:4}p$\times$p, where the '$\times$' is to be read as 'correlated with'. The trajectories are in ascending order of length from the top row to the bottom row.

We can classify the trends of the auto-correlation values for intensity yields into three types of trends: type 1 -- Flat or constant correlation value,
type 2 -- Exponential decay with oscillations, and type 3 -- Anti-correlated oscillations with beats.
Type 1 trends observed in auto-correlation may indicate that, (a) inter-molecular interactions are negligible, (b) the dynamics are too fast to resolve, or (c) the dynamics are too slow to allow observation within the time window. 
Type 2 trends observed are either exponential decay or decay modulated by oscillations. Decay modulated by oscillations indicate binding/unbinding kinetics. 
The oscillatory variations in intensity may also be due to the rotational diffusion of the molecules, periodic conformational changes while bound, oscillation in a harmonic potential well, and stochastic switching between multiple bound substrates.
Anti-correlation in auto-correlation is also observed where the intensity alternates between two opposite levels.
Type 3 trends show anti-correlation with beat patterns suggesting strong binding/unbinding kinetics, where its characteristic lifetime may be extracted from the oscillation pattern of the correlation values.

The auto-correlation plots in figure \ref{figure:4}l$\times$l exhibits type 1 trends. 
The auto-correlation plots in figures \ref{figure:4}e$\times$e, \ref{figure:4}g$\times$g, \ref{figure:4}h$\times$h, \ref{figure:4}i$\times$i, \ref{figure:4}j$\times$j, \ref{figure:4}k$\times$k, \ref{figure:4}m$\times$m, \ref{figure:4}n$\times$n, \ref{figure:4}o$\times$o, and \ref{figure:4}p$\times$p exhibit type 2 trends.
The auto-correlation plots in figure \ref{figure:4}f$\times$f exhibits type 3 trend.
Refer to SI2.pdf for extended data for the analysis of rotational dynamics.
The cross-correlation plots are shown in figures \ref{figure:4}e$\times$f - \ref{figure:4}p$\times$o, where the '$\times$' is to be read as 'correlated with'. The forward cross-correlation, for example, \ref{figure:4}e$\times$f, is followed by the reverse cross-correlation \ref{figure:4}f$\times$e.
None of the cross-correlation plots exhibit type 1 trends.
The cross-correlation plots in figures \ref{figure:4}h$\times$g, \ref{figure:4}l$\times$k, \ref{figure:4}n$\times$m, and \ref{figure:4}o$\times$p exhibit type 2 trends.
The cross-correlation plots in figures \ref{figure:4}e$\times$f, \ref{figure:4}f$\times$e, \ref{figure:4}g$\times$h, \ref{figure:4}i$\times$j, \ref{figure:4}j$\times$i, \ref{figure:4}k$\times$l, and \ref{figure:4}p$\times$o exhibit type 3 trends.
Refer to SI3.pdf for extended data for the analysis of translational dynamics.

The overall analysis shows that the individual molecules exhibit varied behaviour within the same environment. The behaviour is classifiable into the types mentioned earlier. Refer to SI.pdf for extended description of Fig. \ref{figure:4}

\section*{Translational interaction dynamics}

\begin{figure}
    \includegraphics[width=0.95\linewidth]{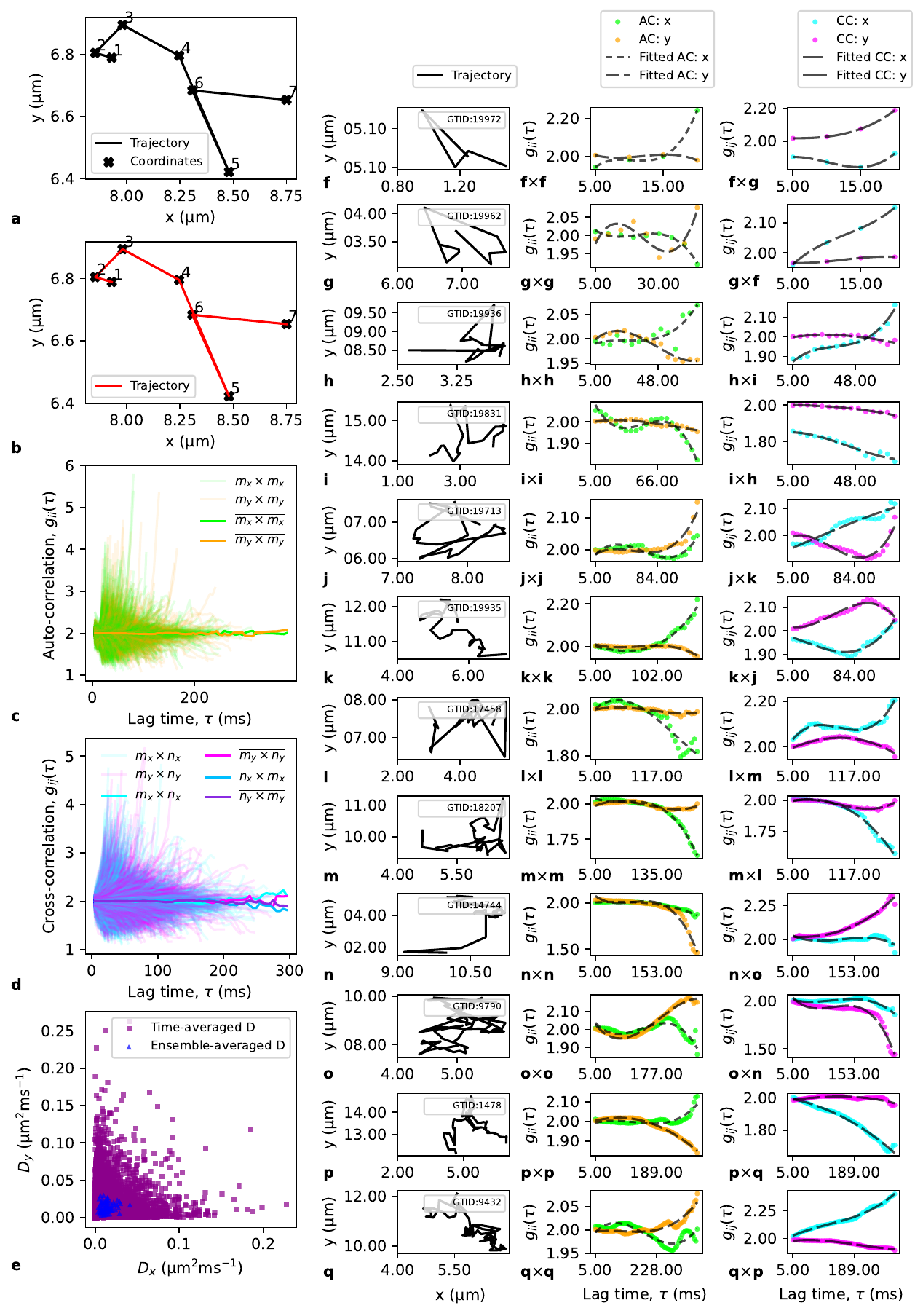}
    \caption{\textbf{Overview of the data produced by the statistical analysis performed on the correlation of position.} \textbf{a}, exemplary trajectory of movement of a molecule with the numbers representing the respective x,y coordinates. \textbf{b}, trajectory of the molecule. \textbf{c}, aggregate plot of autocorrelation of x and y positions over time between individual molecules with averages for x and y represented, of 19881 trajectories. \textbf{d}, aggregate plot of pair-wise cross-correlation of x and position over time between individual molecules with averages for forward and reverse correlation for x and y position shown, for 19881 trajectories. \textbf{e}, a scatter plot of 1-dimensional components of time-averaged diffusion coefficient and ensemble-averaged diffusion coefficient, $D_{x}$ vs $D_{y}$ . \textbf{f}-\textbf{q} are unique tracks, the symbol $\times$ is to be interpreted as 'correlated with'.}
    \label{figure:5}
\end{figure}

To further understand the anomalous diffusion and its relation to the position of the molecule, we performed auto-correlation and pair-wise cross-correlation analyses of the position, resulting in position correlation matrices for each trajectory. In Fig. \ref{figure:5}, we present 12 trajectories and their position correlation analyses.
The data points of a trajectory consists of $x$ and $y$ coordinates describing the position of the tracer at the instant (Fig. \ref{figure:5}a,b).
The aggregate plot of auto-correlation shown in Fig. \ref{figure:5}c shows the extreme heterogeneity of the translation dynamics.
The aggregate plot of cross-correlation shown in Fig. \ref{figure:5}d shows similar heterogeneity of dynamics.
The cross-correlation of the $x$ and $y$ coordinates are performed in both directions.
The plot of $D_x$ vs $D_y$ (Fig. \ref{figure:5}e)of the ensemble and time averages show the difference in spread between the two, hinting at population level non-ergodic diffusion.
The plots in figures \ref{figure:5}f - \ref{figure:5}q show the paths of the trajectories.
The corresponding auto-correlation plots are shown in figures \ref{figure:5}f$\times$f - \ref{figure:5}q$\times$q, and the corresponding cross-correlation plots are shown in figures \ref{figure:5}f$\times$g - \ref{figure:5}q$\times$p. The trajectories are in ascending order of length from the top row to the bottom row.

We can classify the trends of the auto-correlation values for intensity yields into three types of trends: type 1 -- Flat or constant correlation value,
type 2 -- Exponential decay with oscillations, and type 3 -- Anti-correlated oscillations with beats.
Type 1 trends observed in auto-correlation may indicate that, (a) inter-molecular interactions are negligible, (b) the dynamics are too fast to resolve, or (c) the dynamics are too slow to allow observation within the time window. 
Type 2 trends observed are either exponential decay or decay modulated by oscillations. Decay modulated by oscillations indicate binding/unbinding kinetics. 
The oscillatory variations in intensity may also be due to the rotational diffusion of the molecules, periodic conformational changes while bound, oscillation in a harmonic potential well, and stochastic switching between multiple bound substrates.
Anti-correlation in auto-correlation is also observed where the intensity alternates between two opposite levels.
Type 3 trends show anti-correlation with beat patterns suggesting strong binding/unbinding kinetics, where its characteristic lifetime may be extracted from the oscillation pattern of the correlation values.

None of the auto-correlation plots of $x$ coordinates in figure \ref{figure:5} exhibit type 1 trends.
The auto-correlation plots of $x$ coordinates in figures \ref{figure:5}g$\times$g, \ref{figure:5}i$\times$i, \ref{figure:5}l$\times$l, \ref{figure:5}m$\times$m, \ref{figure:5}n$\times$n, \ref{figure:5}o$\times$o, and \ref{figure:5}q$\times$q exhibit type 2 trends.
The auto-correlation plots of $x$ coordinates in figures \ref{figure:5}f$\times$f, \ref{figure:5}h$\times$h, \ref{figure:5}j$\times$j, \ref{figure:5}k$\times$k, and \ref{figure:5}p$\times$p exhibit type 3 trends.
The auto-correlation plots of $y$ coordinates in figures \ref{figure:5}f$\times$f, and \ref{figure:5}m$\times$m exhibit type 1 trends.
The auto-correlation plots of $y$ coordinates in figures \ref{figure:5}h$\times$h, \ref{figure:5}i$\times$i, \ref{figure:5}k$\times$k, \ref{figure:5}l$\times$l, \ref{figure:5}n$\times$n, and \ref{figure:5}p$\times$p exhibit type 2 trends.
The auto-correlation plots of $y$ coordinates in figures \ref{figure:5}g$\times$g, \ref{figure:5}j$\times$j, \ref{figure:5}o$\times$o, and \ref{figure:5}q$\times$q exhibit type 3 trends.

The cross-correlation plot of $x$ coordinates in figure \ref{figure:5}n$\times$o, and \ref{figure:5}o$\times$n exhibit type 1 trend.
The cross-correlation plots of $x$ coordinates in figures \ref{figure:5}i$\times$h, \ref{figure:5}m$\times$l, and \ref{figure:5}p$\times$q exhibit type 2 trend.
The cross-correlation plots of $x$ coordinates in figures \ref{figure:5}f$\times$g, \ref{figure:5}g$\times$f, \ref{figure:5}h$\times$i, \ref{figure:5}j$\times$k, \ref{figure:5}k$\times$j, \ref{figure:5}l$\times$m, and \ref{figure:5}q$\times$p exhibit type 3 trends.
The cross-correlation plots of $y$ coordinates in figures \ref{figure:5}g$\times$f, and \ref{figure:5}h$\times$i show type 1 trends.
The cross-correlation plots of $y$ coordinates in figures \ref{figure:5}i$\times$h, \ref{figure:5}l$\times$m, \ref{figure:5}o$\times$n, \ref{figure:5}p$\times$q, and \ref{figure:5}q$\times$p exhibit type 2 trends.
The cross-correlation plots of $y$ coordinates in figures \ref{figure:5}f$\times$g, \ref{figure:5}j$\times$k, \ref{figure:5}k$\times$j, \ref{figure:5}m$\times$l, and \ref{figure:5}n$\times$o exhibit type 3 trends.

The overall analysis shows that the individual molecules exhibit varied behaviour within the same environment. The behaviour is classifiable into the types mentioned earlier. Refer to SI.pdf for extended description of Fig. \ref{figure:5}.

We observe that investigation of trivial molecules in a minimally perturbative environment is not reported, and forms the motivation for this study. Further, we argue that attempting to model diffusion with a single diffusion coefficient, between or within trajectories is erroneous in the realm of single-molecule dynamics.

\section*{Strong non-ergodic diffusion}

We performed tests to obtain information about the ergodicity of the diffusion system. 
For an ergodic diffusion system, $D_{ta} \approx D_{ea}$, where $D_{ta}$ is the time-averaged diffusion coefficient and $D_{ea}$ is the ensemble-averaged diffusion coefficient, and it is expected that the value of ergodicity breaking parameter (EBP) tends to 0.
The aforementioned values are presented in table \ref{tab:1}. The $x_{min}$ (minimum of x-component) of $D_{ea}$ compared with $D_{ta}$ vary by nearly 2 orders of magnitude. The $y_{min}$ (minimum of y-component) of $D_{ea}$ compared with $D_{ta}$ vary by over 3 orders of magnitude. Likewise, for $x_{max}$ and $y_{max}$ of $D_{ea}$ compared with $D_{ta}$ vary by an order of magnitude. The EBP of x-component and y-component have a value of 2.966 and 3.026 respectively, confirming that single-molecule diffusions are strongly non-ergodic in nature.

\begin{table}[h]
    \centering
        \caption{Strong non-ergodicity observed in anisotropic orthogonal x and y components (comps with minimum and maximum values) of single-molecule diffusions from ensemble averaged diffusion ($D_\text{ea}$), time-averaged diffusion ($D_\text{ta}$) across 19881 molecules; 
        and overall ergodicity breaking parameter (EBP)}
    \begin{tabular}{lll||lll}
        \toprule
        comps & $D_\text{ea}~(\upmu\text{m}^2/\text{ms})$ & $D_\text{ta}~(\upmu\text{m}^2/\text{ms})$ & comps & EBP & $\sigma_{D}$ \\
        \midrule
        $\text{x}_\text{min}$ & $3.389 \times 10^{-6}$ & $1.028\times 10^{-8}$ & \multirow{2}{*}{x} & \multirow{2}{*}{2.966} & \multirow{2}{*}{\num{1.367d-2}} \\
        $\text{y}_\text{min}$ & $2.913\times 10^{-6}$ & $8.169\times 10^{-9}$ & & & \\
        $\text{x}_\text{max}$ & $4.127\times 10^{-5}$ & $2.276\times 10^{-4}$ & \multirow{2}{*}{y} & \multirow{2}{*}{3.026} & \multirow{2}{*}{\num{1.436d-2}} \\
        $\text{y}_\text{max}$ & $2.991\times 10^{-5}$ & $2.623\times 10^{-4}$ & && \\
        $\text{x}_\text{mean}$ & $1.398\times 10^{-5}$ & $7.698\times 10^{-6}$ & \multirow{2}{*}{} & \multirow{2}{*}{} & \\
        $\text{y}_\text{mean}$ & $1.433\times 10^{-5}$  & $7.969 \times 10^{-6}$ & & & \\
        \bottomrule& 
    \end{tabular}
    \label{tab:1}
\end{table}

\label{sec:discussion_flow_electrostatics}

However, we have identified certain limitations in this study.
The molecules are approximately \qty{1}{nm} in diameter, therefore the images of the single-molecule are diffraction-limited. The effective pixel size of 130 nm allows multiple molecules to contribute to a single pixel, therefore the trajectories may be of single-molecules as well as small aggregates due to London-van der Waals forces. We have studied diffusion coefficient with respect to intensity, and the corresponding intensity histogram to ascertain whether the trajectories are from multiple molecules, or from single-molecules.
The tracking method used does not account for the splitting or merging of aggregates.
Further, it is possible for the same molecule to appear as multiple trajectories, as trajectories terminate when the particle tracker loses track of the molecule and the same molecule to be recorded as a new trajectory elsewhere, therefore the number of trajectories does not reflect the number of distinct single-particles.
Despite the limitations, the population study of single-molecule dynamics break the fundamental assumptions of statistical mechanics demanding revision of the classical ergodic-homogeneous diffusion frame and statistical mechanics.

\section*{Methods}

\subsection*{Single-molecule sample preparation}
Single fluorescent molecules were prepared by diluting Atto-488 dye to 100~nM in a 1:1 (v/v) mixture of water and acetone. 
A 100~µL droplet of this solution was deposited onto a 150~µm-thick glass cover-slip (Menzel, Fisher Scientific). 
cover-slips were cleaned by rinsing with isopropanol and air-drying. 
All measurements were performed at 25~°C and 50\% relative humidity.

\subsection*{Microscope configuration}
Single-molecule imaging at the glass–liquid interface was performed on an inverted microscope configured for objective-type total internal reflection fluorescence (TIRF) illumination. 
A 488~nm continuous-wave laser (Coherent Inc.) provided excitation through an oil-immersion objective, NA~$=$~1.49 (UAPON TIRF, Olympus, Japan). 
Illumination exploited total internal reflection at the glass/solution interface—using frustrated total internal reflection (FTIR). 
By utilising a high numerical aperture objective lens, we took advantage of the lens’ limited depth of focus. 
This enabled us to selectively illuminate and detect only a thin layer of the surface, creating an optimal condition to eliminate any signals from freely diffusing fluorescent molecules in the three-dimensional bulk diffusion zone, as depicted in Fig.~\ref{fig:1}. 
Through the use of FTIR, the illuminated layer could be expanded by coupling the excitation light into the high-refractive index medium at an angle greater than the critical angle. 
This resulted in the excitation light reflecting back and forth at the interface, thereby increasing the illuminated area. 
Consequently, a larger number of single molecules could be simultaneously detected, allowing for higher throughput and statistical analysis of single-molecule diffusion. 
Additional details on the FTIR measurement are given in S1.

\subsection*{Image acquisition}
Fluorescence emission was recorded with a scientific CMOS camera (QImaging OptiMOS). 
Movies were acquired at 200~frames~s$^{-1}$ (frame interval $\Delta t = 1/200~\mathrm{s} \approx 5$~ms per frame). 
Representative frames from the time series illustrate real-time two-dimensional (2D) surface diffusion (e.g., frame indices~100,~902,~and~4747), with individual molecular tracks rendered in distinct colours for visualization (Fig.~\ref{Figure:2}d). Additional information about image acquisition as well as three movies are given in the supplement section S2. 
The camera has a pixel size of \qty{6.5}{\upmu m}, where the images were acquired with a pixel binning of 2x, thus making the binned pixel size \qty{13}{\upmu m}. The optical setup had an effective magnification of \qty{100}{x}. The effective pixel size at the image plane is then $13/100=0.13$\unit{\upmu m}.    

\subsection*{Single-molecule localisation and tracking}
Raw image sequences were subjected to standard single-particle localization and trajectory linking to obtain time-resolved 2D tracks of individual molecules confined to the surface-proximal region. 
The resulting single-molecule trajectories constitute the primary data throughout this work (Fig.~\ref{Figure:2}b), including simulated examples for comparison with experiments. A schematic of the 3D bulk-diffusion region and the restricted surface-diffusion zone probed by TIRF/HILO is shown in Fig.~\ref{Figure:2}a. 
The optical layout of the TIRF/HILO setup, including the 488~nm excitation path, high-NA objective, and sCMOS detection arm, is shown in Fig.~\ref{Figure:2}c. 
Figure~\ref{Figure:2}d presents representative frames from live acquisitions, with tracks overlaid to illustrate single-molecule motion along the surface.

\subsection*{Change-point analysis}
To identify dynamical heterogeneity within trajectories, we applied a change-point detection algorithm to the time series of displacements. 
Segmentation outputs were used to delineate putative transitions between diffusive states and to quantify residence times within the surface-diffusion zone versus excursions toward the bulk-diffusion zone schematized in Fig.~\ref{Figure:2}a. 
The details of the change-point analysis  are given in the Supplementary material S4.

\subsection*{Correlation analysis}
Correlation analyses of intensity and position were performed. Auto-correlation was computed for a total of 19881 trajectories, with lag times. We performed computation of pairwise cross-correlation due to the constraint of computational feasibility. The pairwise cross-correlation is performed such that the correlation between a first and second trajectory is computed as the cross-correlation for the first trajectory, while the correlation between the second and first trajectory is computed to obtain the cross-correlation values of the second trajectory. Likewise, the cross-correlation was computed for a total of 19881 trajectories, with the trajectories ordered by ascending length.

\subsection*{Ergodicity tests}

We applied two tests for testing the ergodicity of the diffusion system. For an ergodic system the $D_{ta} \approx D_{ea}$ should hold true, The $D_{ta}$ is the time-averaged diffusion coefficient defined as:
\begin{equation*}
    \frac{1}{N} \sum_{i=1}^N \frac{\overline{\delta_{i}^2}}{2t_i}
\end{equation*}
where N is the number of trajectories, $\overline{\delta_i^2}$ is the mean-squared displacement of the $\mathrm{i^{th}}$ trajectory, and $t_i$ is the total time elapsed for the $\mathrm{i^{th}}$ trajectory, where $\overline{\delta_i^2}$ is defined as:
\begin{equation*}
    \frac{1}{T_i-1} \sum_{t=1}^{T_i} |\mathbf{X_i}(t) - \mathbf{X_i}(0)|^2 
\end{equation*}
where $T_i$ is the total number of time steps for the $\mathrm{i^{th}}$trajectory, $\mathbf{X_i}$ is the position vector, and t is the discrete time step duration.

The $D_{ea}$ is the ensemble averaged diffusion coefficient defined as:
\begin{equation*}
    \frac{1}{N} \sum_{i=1}^{N} \frac{\overline{\delta_{i,\Delta t}^2}}{2\Delta t}
\end{equation*}
where N is the total number of frames, $\overline{\delta_{i, \Delta t}^2}$ is the instantaneous mean-squared displacement of all the molecules in the $\mathrm{i^{th}}$ frame, and $\Delta t$ is the discrete time step duration, where $\overline{\delta_{\Delta t}^2}$ is defined as: 
\begin{equation*}
    \sum_{j=1}^{M} | \mathbf{X_{i,j}}( t + \Delta t ) - \mathbf{X_{i,j}}(t)|^2
\end{equation*}
where $\Delta t$ is the discrete time step duration, M is the total number of particles in the $\mathrm{i^{th}}$ frame, $\mathbf{X_{i,j}}$ is the $\mathrm{j^{th}}$ position vector in the $\mathrm{i^{th}}$ frame.

The ergodicity breaking parameter (EBP) is defined as:
\begin{equation*}
    EBP = \frac{\langle \overline{\delta^2}^2 \rangle - \langle \overline{\delta^2} \rangle^2}{\langle \overline{\delta^2} \rangle^2}
\end{equation*}

\bibliography{Ref.bib}

@article{agmon_transient_1983,
	title = {Transient kinetics of chemical reactions with bounded diffusion perpendicular to the reaction coordinate: {Intramolecular} processes with slow conformational changes},
	volume = {78},
	issn = {0021-9606, 1089-7690},
	shorttitle = {Transient kinetics of chemical reactions with bounded diffusion perpendicular to the reaction coordinate},
	url = {https://pubs.aip.org/jcp/article/78/11/6947/439467/Transient-kinetics-of-chemical-reactions-with},
	doi = {10.1063/1.444643},
	language = {en},
	number = {11},
	urldate = {2026-12-19},
	journal = {The Journal of Chemical Physics},
	author = {Agmon, Noam and Hopfield, J. J.},
	month = jun,
	year = {1983},
	pages = {6947--6959},
}

@article{lu_single-molecule_1998,
	title = {Single-{Molecule} {Enzymatic} {Dynamics}},
	volume = {282},
	url = {https://www.sciencemag.org/lookup/doi/10.1126/science.282.5395.1877},
	doi = {10.1126/science.282.5395.1877},
	number = {5395},
	urldate = {2026-12-19},
	journal = {Science},
	author = {Lu, H Peter and Xun, Luying and Xie, X Sunney},
	month = dec,
	year = {1998},
	pages = {1877--1882},
}

@article{berthier_comment_2023,
	title = {Comment on “{Fickian} {Non}-{Gaussian} {Diffusion} in {Glass}-{Forming} {Liquids}”},
	volume = {131},
	issn = {0031-9007, 1079-7114},
	url = {https://link.aps.org/doi/10.1103/PhysRevLett.131.119801},
	doi = {10.1103/PhysRevLett.131.119801},
	language = {en},
	number = {11},
	urldate = {2026-11-03},
	journal = {Physical Review Letters},
	author = {Berthier, L. and Flenner, E. and Szamel, G.},
	month = sep,
	year = {2023},
	pages = {119801},
}

@article{krapf_spectral_2019,
	title = {Spectral {Content} of a {Single} {Non}-{Brownian} {Trajectory}},
	volume = {9},
	issn = {2160-3308},
	url = {https://link.aps.org/doi/10.1103/PhysRevX.9.011019},
	doi = {10.1103/PhysRevX.9.011019},
	language = {en},
	number = {1},
	urldate = {2026-11-04},
	journal = {Physical Review X},
	author = {Krapf, Diego and Lukat, Nils and Marinari, Enzo and Metzler, Ralf and Oshanin, Gleb and Selhuber-Unkel, Christine and Squarcini, Alessio and Stadler, Lorenz and Weiss, Matthias and Xu, Xinran},
	month = jan,
	year = {2019},
	pages = {011019},
}

@article{cai_stochastic_2006,
	title = {Stochastic protein expression in individual cells at the single molecule level},
	volume = {440},
	issn = {0028-0836, 1476-4687},
	url = {https://www.nature.com/articles/nature04599},
	doi = {10.1038/nature04599},
	language = {en},
	number = {7082},
	urldate = {2026-11-03},
	journal = {Nature},
	author = {Cai, Long and Friedman, Nir and Xie, X. Sunney},
	month = mar,
	year = {2006},
	pages = {358--362},
}

@article{eggeling_direct_2009,
	title = {Direct observation of the nanoscale dynamics of membrane lipids in a living cell},
	volume = {457},
	issn = {0028-0836, 1476-4687},
	url = {https://www.nature.com/articles/nature07596},
	doi = {10.1038/nature07596},
	language = {en},
	number = {7233},
	urldate = {2026-11-03},
	journal = {Nature},
	author = {Eggeling, Christian and Ringemann, Christian and Medda, Rebecca and Schwarzmann, Günter and Sandhoff, Konrad and Polyakova, Svetlana and Belov, Vladimir N. and Hein, Birka and Von Middendorff, Claas and Schönle, Andreas and Hell, Stefan W.},
	month = feb,
	year = {2009},
	pages = {1159--1162},
}

@article{elf_probing_2007,
	title = {Probing {Transcription} {Factor} {Dynamics} at the {Single}-{Molecule} {Level} in a {Living} {Cell}},
	volume = {316},
	issn = {0036-8075, 1095-9203},
	url = {https://www.science.org/doi/10.1126/science.1141967},
	doi = {10.1126/science.1141967},
	language = {en},
	number = {5828},
	urldate = {2026-11-03},
	journal = {Science},
	author = {Elf, Johan and Li, Gene-Wei and Xie, X. Sunney},
	month = may,
	year = {2007},
	pages = {1191--1194},
}

@article{yu_probing_2006,
	title = {Probing {Gene} {Expression} in {Live} {Cells}, {One} {Protein} {Molecule} at a {Time}},
	volume = {311},
	issn = {0036-8075, 1095-9203},
	url = {https://www.science.org/doi/10.1126/science.1119623},
	doi = {10.1126/science.1119623},
	language = {en},
	number = {5767},
	urldate = {2026-11-03},
	journal = {Science},
	author = {Yu, Ji and Xiao, Jie and Ren, Xiaojia and Lao, Kaiqin and Xie, X. Sunney},
	month = mar,
	year = {2006},
	pages = {1600--1603},
}

@article{hu_dynamics_2016,
	title = {The dynamics of single protein molecules is non-equilibrium and self-similar over thirteen decades in time},
	volume = {12},
	issn = {1745-2473, 1745-2481},
	url = {https://www.nature.com/articles/nphys3553},
	doi = {10.1038/nphys3553},
	language = {en},
	number = {2},
	urldate = {2026-11-03},
	journal = {Nature Physics},
	author = {Hu, Xiaohu and Hong, Liang and Dean Smith, Micholas and Neusius, Thomas and Cheng, Xiaolin and Smith, Jeremy C.},
	month = feb,
	year = {2016},
	pages = {171--174},
}

@article{kindermann_nonergodic_2017,
	title = {Nonergodic diffusion of single atoms in a periodic potential},
	volume = {13},
	issn = {1745-2481},
	url = {https://doi.org/10.1038/nphys3911},
	doi = {10.1038/nphys3911},
	number = {2},
	journal = {Nature Physics},
	author = {Kindermann, Farina and Dechant, Andreas and Hohmann, Michael and Lausch, Tobias and Mayer, Daniel and Schmidt, Felix and Lutz, Eric and Widera, Artur},
	month = feb,
	year = {2017},
	pages = {137--141},
}

@Article{Kindermann2017,
author={Kindermann, Farina
and Dechant, Andreas
and Hohmann, Michael
and Lausch, Tobias
and Mayer, Daniel
and Schmidt, Felix
and Lutz, Eric
and Widera, Artur},
title={Nonergodic diffusion of single atoms in a periodic potential},
journal={Nature Physics},
year={2017},
month={Feb},
day={01},
volume={13},
number={2},
pages={137-141},
issn={1745-2481},
doi={10.1038/nphys3911},
url={https://doi.org/10.1038/nphys3911}
}

@article{ruggeri2017single,
  title={Single-molecule electrometry},
  author={Ruggeri, Francesca and Zosel, Franziska and Mutter, Natalie and R{\'o}{\.z}ycka, Miros{\l}awa and Wojtas, Magdalena and O{\.z}yhar, Andrzej and Schuler, Benjamin and Krishnan, Madhavi},
  journal={Nature Nanotechnology},
  volume={12},
  number={5},
  pages={488--495},
  year={2017},
  publisher={Nature Publishing Group UK London}
}

@article{Keller1984,
  title={Laser-induced fluorescence of flowing samples as an approach to single-molecule detection in liquids},
  author={Dovichi, Norman J and Martin, John C and Jett, James H and Trkula, Mitchell and Keller, Richard A},
  journal={Analytical chemistry},
  volume={56},
  number={3},
  pages={348--354},
  year={1984},
  publisher={ACS Publications}
}

@article{moerner1989optical,
  title={Optical detection and spectroscopy of single molecules in a solid},
  author={Moerner, William E and Kador, Lothar},
  journal={Physical review letters},
  volume={62},
  number={21},
  pages={2535},
  year={1989},
  publisher={APS}
}

@article{montiel2006quantitative,
  title={Quantitative characterization of changes in dynamical behavior for single-particle tracking studies},
  author={Montiel, D and Cang, Hu and Yang, H},
  journal={The Journal of Physical Chemistry B},
  volume={110},
  number={40},
  pages={19763--19770},
  year={2006},
  publisher={ACS Publications}
}

@article{einstein1905molekularkinetischen,
  title={{\"U}ber die von der molekularkinetischen Theorie der W{\"a}rme geforderte Bewegung von in ruhenden Fl{\"u}ssigkeiten suspendierten Teilchen},
  author={Einstein, Albert},
  journal={Annalen der physik},
  volume={4},
  year={1905}
}

@article{WatkinsDetectionIntensityChange2005,
  title = {Detection of {{Intensity Change Points}} in {{Time-Resolved Single-Molecule Measurements}}},
  author = {Watkins, Lucas P. and Yang, Haw},
  year = {2005},
  journal = {The Journal of Physical Chemistry B},
  shortjournal = {J. Phys. Chem. B},
  volume = {109},
  number = {1},
  pages = {617--628},
  issn = {1520-6106, 1520-5207},
  doi = {10.1021/jp0467548},
  langid = {english}
}

@article{YinDetectionVelocityDiffusion2018,
  title = {Detection of {{Velocity}} and {{Diffusion Coefficient Change Points}} in {{Single-Particle Trajectories}}},
  author = {Yin, Shuhui and Song, Nancy and Yang, Haw},
  year = {2018},
  journal = {Biophysical Journal},
  shortjournal = {Biophysical Journal},
  volume = {115},
  number = {2},
  pages = {217--229},
  issn = {00063495},
  doi = {10.1016/j.bpj.2017.11.008},
  langid = {english}
}

@article{enderlein2000positional,
  title={Positional and temporal accuracy of single molecule tracking},
  author={Enderlein, J{\"o}rg},
  journal={Single Molecules},
  volume={1},
  number={3},
  pages={225--230},
  year={2000},
  publisher={Wiley Online Library}
}

@article{fick1855ueber,
  title={Ueber diffusion},
  author={Fick, Adolf},
  journal={Annalen der physik},
  volume={170},
  number={1},
  pages={59--86},
  year={1855},
  publisher={Wiley Online Library}
}

@article{jett1989high,
  title={High-speed DNA sequencing: an approach based upon fluorescence detection of single molecules},
  author={Jett, James H and Keller, Richard A and Martin, John C and Marrone, Babetta L and Moyzis, Robert K and Ratliff, Robert L and Seitzinger, Newton K and Shera, E Brooks and Stewart, Carleton C},
  journal={Journal of biomolecular structure and dynamics},
  volume={7},
  number={2},
  pages={301--309},
  year={1989},
  publisher={Taylor \& Francis}
}

@article{orrit1990single,
  title={Single pentacene molecules detected by fluorescence excitation in a p-terphenyl crystal},
  author={Orrit, Michel and Bernard, J},
  journal={Physical review letters},
  volume={65},
  number={21},
  pages={2716},
  year={1990},
  publisher={APS}
}

@article{enderlein2012polymer,
  title={Polymer dynamics, fluorescence correlation spectroscopy, and the limits of optical resolution},
  author={Enderlein, J{\"o}rg},
  journal={Physical Review Letters},
  volume={108},
  number={10},
  pages={108101},
  year={2012},
  publisher={APS}
}

@article{enderlein1999new,
  title={New approach to fluorescence spectroscopy of individual molecules on surfaces},
  author={Enderlein, J{\"o}rg},
  journal={Physical review letters},
  volume={83},
  number={19},
  pages={3804},
  year={1999},
  publisher={APS}
}

@article{schutz1997single,
  title={Single-molecule microscopy on model membranes reveals anomalous diffusion},
  author={Sch{\"u}tz, Gerhard J and Schindler, Hansgeorg and Schmidt, Thomas},
  journal={Biophysical journal},
  volume={73},
  number={2},
  pages={1073--1080},
  year={1997},
  publisher={Elsevier}
}

@article{fakhri2010brownian,
  title={Brownian motion of stiff filaments in a crowded environment},
  author={Fakhri, Nikta and MacKintosh, Frederick C and Lounis, Brahim and Cognet, Laurent and Pasquali, Matteo},
  journal={Science},
  volume={330},
  number={6012},
  pages={1804--1807},
  year={2010},
  publisher={American Association for the Advancement of Science}
}

@article{gao2026nanoscale,
  title={Nanoscale domains govern local diffusion and ageing within fused-in-sarcoma condensates},
  author={Gao, Guoming and Sumrall, Emily R and Walter, Nils G},
  journal={Nature Nanotechnology},
  volume={21},
  number={2},
  pages={249--258},
  year={2026},
  publisher={Nature Publishing Group UK London}
}

@article{bel2005weak,
  title={Weak ergodicity breaking in the continuous-time random walk},
  author={Bel, Golan and Barkai, Eli},
  journal={Physical review letters},
  volume={94},
  number={24},
  pages={240602},
  year={2005},
  publisher={APS}
}

@article{lubelski2008nonergodicity,
  title={Nonergodicity mimics inhomogeneity in single particle tracking},
  author={Lubelski, Ariel and Sokolov, Igor M and Klafter, Joseph},
  journal={Physical review letters},
  volume={100},
  number={25},
  pages={250602},
  year={2008},
  publisher={APS}
}

@article{weigel2011ergodic,
  title={Ergodic and nonergodic processes coexist in the plasma membrane as observed by single-molecule tracking},
  author={Weigel, Aubrey V and Simon, Blair and Tamkun, Michael M and Krapf, Diego},
  journal={Proceedings of the National Academy of Sciences},
  volume={108},
  number={16},
  pages={6438--6443},
  year={2011},
  publisher={National Academy of Sciences}
}

@article{jeon2011vivo,
  title={In vivo anomalous diffusion and weak ergodicity breaking of lipid granules},
  author={Jeon, Jae-Hyung and Tejedor, Vincent and Burov, Stas and Barkai, Eli and Selhuber-Unkel, Christine and Berg-S{\o}rensen, Kirstine and Oddershede, Lene and Metzler, Ralf},
  journal={Physical review letters},
  volume={106},
  number={4},
  pages={048103},
  year={2011},
  publisher={APS}
}

\section*{Acknowledgement}
We are thankful to Joerg Enderlein (Goettingen) for the initial countless discussions during 2012-2016 about tracking diffusion of single molecules and commenting on the experimental findings at the early phase.  
Our sincere acknowledgement to Tuomas Knowles (Cambridge) and Jeremy Baumberg (Cambridge) for the scientific discussions and Ulrich Keyser (Cambridge) for providing some of the test samples, giving his encouragement and productive comments on the manuscript. 
We are also thankful to  Natalia Berloff (Cambridge) for the scientific discussion. 

SG is grateful to the German Research Foundation and Isaac Newton Trust for funding and The Royal Society for endorsement of this research.  
JRH was supported by the EPSRC Sensor CDT, University of Cambridge. 
SG, MG, GMR, and KVC are thankful to Honeywell India CSR and Foundation for Science Innovation and Development, Indian Institute of Science Bangalore (FSID-IISc) for funding provided in ICeNd Bangalore. 
We thank Maxwell Centre of the University of Cambridge for providing the experimental resources.  
We also thank nanoDTC and Centre for Misfolding Diseases of the University of Cambridge for samples and experimental resources.

\end{document}